Letter

# The matter creation cosmology: A kinetic approach

S.R.G. Trevisani

*Departamento de Astronomia, Universidade de São Paulo Rua do Matão, 1226 - 05508-900, São Paulo, SP, Brazil*

ABSTRACT

The action of dissipative mechanisms described in flat FLRW geometry is associated with the manifestation of negative pressure terms, capable of causally justifying the dynamical regime of the *Cosmos* (accelerated expansion) without the need to consider the presence/action of any dark energy term (*i.e.* thus reducing the "*dark sector*"). The only two dissipative mechanisms possibly arising in the metric in question are the (cosmics) bulk viscosity and matter creation. In this *paper*, we will consider the gravitationally induced creation of particles by the Universe expansion as the only (concomitant with the expansion) energetic mechanism present in the *Cosmos*. The original result presented in this work consists in the obtaining, via microscopic (kinetic) formulation, of a new possible form for the rate of matter creation.

## 1. Introduction

The Cosmic Concordance Model ($\Lambda$CDM), adopted as responsible for the best theoretical fit to current observations [1], is spatially flat and composed by radiation, matter, and the cosmological constant $\Lambda$ [2]. Evidence indicates that most of the matter in the Universe is not baryonic: is the Cold Dark Matter (CDM). Baryonic matter corresponds to $(\Omega_{\rm B})_0 \approx 0.04$ (of what is observed today), while the estimated amount for CDM is about six times greater: $(\Omega_{\rm DM})_0 \approx 0.26$. The dominant energy density, however, is not dominated by radiation and/or matter, but by $\Lambda$, with $(\Omega_\Lambda)_0 = 1 - (\Omega_{\rm M})_0 - (\Omega_\gamma)_0 \approx 0.70$ [2,3].

The "inflation" model [2,3] is used to describe the early stages of the Universe, including the generation of the thermal bath in which all the components of the primordial Universe were immersed. The solutions proposed by this model for $(i)$ the "horizon problem" [4] and $(ii)$ the Universe being asymptotically flat ("flatness") [5] (important issues governed by the inflationary model) are not only impressive, but also quite predictive and considerably simple.

We will assume from here that, although the initial inflation was promoted under the dominance of a vacuum state, its energy density was entirely converted into the creation of particles and the formation of the primitive thermal bath, as is generally assumed in many models of spontaneous symmetry breaking [6]. It is also understood that any subsequent phase transition was incapable of generating a vacuum state potentially capable of accelerating the Universe at later times.

The basic energetic mechanism adopted here is the *gravitationally induced creation of particles by the Universe expansion*, a process already investigated in relativistic cosmology from both macroscopic and microscopic points of view. The first is based on the non-equilibrium thermodynamics (irreversible process) approach [7], while the second is based or on methods and techniques of the "quantum field theory in curved space-times" on relativistic kinetic approach [8].

The motivation that leads us to address the mechanism of cosmic matter creation [9] is to reduce the "*dark sector*" [10] *i.e.* to suppress the need to assume the presence/action of some term of dark energy to causally justify the accelerated expansion of the Universe. In other words, our goal here is to propose the action of some new physical mechanism as being capable of justify the present dynamical regime of the *Cosmos*.

About a decade ago, a cosmology based on the "*adiabatic*" creation (*i.e.* with time-constant specific entropy: $\dot{\sigma} = 0$) of CDM was proposed: the CCDM model [11]. The cosmic history of this model (without dark energy) is similar to that of $\Lambda$. In particular, the transition from the deceleration phase to the late acceleration phase occurs at the same *redshift*. It has also been demonstrated that CCDM cosmology is equivalent to $\Lambda$CDM even at perturbed levels (linear and non-linear) [12]. A large class of CCDM-type models, defined by different creation rates, was also tested through a Bayesian statistical analysis applied to data corresponding to luminosity curves associated with Supernovae Type Ia . Even more interestingly, a single-component kinetic theoretical approach, based on a modified relativistic Boltzmann equation (BE), with matter creation, was also proposed, and CCDM cosmology was kinetically recovered [13].

It is worth reiterating that the results presented here are valid for the creation of any species decoupled from the cosmological multifluid [14].

In this *paper*, in Section 2, we first discuss the theoretical modeling associated with the formulation that describes cosmological (in flat

*E-mail address:* strevisanijr@usp.br

FLRW geometry) dissipative mechanisms. So in Section 3 we determine the form for the pressure term arising from the matter creation in the thermodynamical formulation, as well as mentioning the form of the temperature evolution law in the same context and formalism. Having done this, in Section 4 a relativistic kinetic description for this same irreversible process in the expanding *Cosmos* is developed, and its results were closely compared to those obtained via thermodynamics. Comparing the macroscopic and kinetically obtained results, it is noted that the expressions for the creation pressure and the temperature evolution law ($\dot{T}/T$) are identical. Analytical expressions for the rate of entropy generation (due to the presence of the energetic mechanism in question: the cosmic matter creation) are also provided in both approaches, and some of their implications are discussed.

At the end of the section dealing with the form for the temperature evolution law obtained in the kinetic formulation, we discuss the creation of CMB photons (regime under high temperature conditions). Here we present a relationship with observational data associated with the temperature evolution law as a function of *redshift*.

Finally, in Section 5 we present the original result corresponding to this work: a possible form (obtained microscopically) for the rate of creation of the number of particles or of entropy, since both are identical in the regime under the condition we adopted of the specific entropy of the system being constant, *i.e.* the creation regime being "*adiabatic*", considering the kinetic term a first-order element in the scalar $\phi$ that perturbs the equilibrium distribution function: $\mathcal{C}(E) \equiv \phi\Gamma$.

## 2. Macroscopic description of dissipative mechanisms

Adopt to describe the *Cosmos* the flat FLRW geometry:

$$ds^2 = dt^2 - a^2(t)\left(dx^2 + dy^2 + dz^2\right), \tag{1}$$

where $a(t)$ corresponds to the so-called scale factor, and for which is well know that the only non-nulls Christoffel symbols $\Gamma^{\lambda}_{\mu\nu}$ related to the representation of the curvature of this spacetime description are [3]

$$\Gamma^{i}_{0j} = \frac{\dot{a}}{a}\delta^{i}_{j} \equiv H\delta^{i}_{j} \quad \text{and} \quad \Gamma^{0}_{ij} = -\frac{\dot{a}}{a}g_{ij} \equiv -Hg_{ij} \ , \tag{2}$$

where a "*overdot*" means time derivative and $H$ is called the Hubble parameter.

Also consider the Energy-Momentum (EMT) $T^{\mu\nu}$ and Einstein $G^{\mu\nu}$ tensors as related by the so-called Einstein Field Equations (EFE)

$$T^{\mu\nu} = m_{\text{P}}^2 G^{\mu\nu} \ , \tag{3}$$

where the constant $m_{\text{P}} \equiv (8\pi G)^{-1/2}$ represents the reduced Planck mass and

$$T^{\mu\nu} = (\rho + \bar{P})U^{\mu}U^{\nu} - \bar{P}g^{\mu\nu} \ , \tag{4}$$

with $\bar{P}$ being the "Cosmological Pressure" (of the material fluid component).

### 2.1. Dissipative mechanisms

Consider also that the disturbance in the thermodynamic equilibrium of the cosmological fluid in question can be regulated in terms of

$$T^{\mu\nu} = T^{\mu\nu}_{(0)} + \Delta T^{\mu\nu} \ , \tag{5}$$

where $T^{\mu\nu}_{(0)}$ corresponds to the EMT assigned to some perfect fluid in thermodynamic equilibrium and $\Delta T^{\mu\nu}$ is a term that manifest itself due to the presence of dissipative mechanisms (that generate entropy).

Establishing

$$\rho \equiv U_{\mu}U_{\nu}T^{\mu\nu} \tag{6}$$

(*i.e.* that the energy density at rest is always the same in any comovel *frame*) and so, in the (4), that

$$\bar{P} \equiv P_{(0)} + P_{(\Delta)} \ , \tag{7}$$

where $P_{(0)}$ is the isotropic (and in equilibrium) pressure associated to this cenario, and we identified a relationship that conditions the presence ($\Delta T^{\mu\nu} \neq 0$) and the action $[P_{(\Delta)}]$ of dissipative mechanisms under our geometry

$$\Delta T^{\mu\nu} \equiv P_{(\Delta)}(U^{\mu}U^{\nu} - g^{\mu\nu}) \ : \tag{8}$$

only processes that, of their action, arises the generation of terms with the dynamical aspect of pressure (*i.e.* that propagates in the direction of the "tensorial projector") manifest themselves [15].

The expression that identifies the production of entropy and the manifestation of dynamic terms (of a dissipative nature) (see Appendix A) is worth

$$S^{\mu}_{;\mu} = -\frac{U_{\mu}}{T}\frac{\partial}{\partial x^{\nu}}(\Delta T^{\mu\nu}) - \frac{n\mu}{T}\Gamma_{\text{N}} = s\Gamma_{\text{S}} > 0 \ , \tag{9}$$

where $\Gamma_{\text{N}}$ represents the creation rate of particle's number and $\Gamma_{\text{S}}$ of the entropy.

### 2.2. Cosmological macroscopic matter creation

In the presence of a (gravitationally induced) particle source, the equilibrium equation for the divergence of the particle current density $N^{\mu} \equiv nU^{\mu}$ becomes

$$N^{\mu}_{;\mu} = \dot{n} + n\Theta \equiv n\Gamma_{\text{N}}, \tag{10}$$

with

$$U^{\mu}_{;\mu} = \frac{1}{\sqrt{a^6}}\frac{\partial}{\partial t}(a^3U^0) = 3H \equiv \Theta \ , \tag{11}$$

where $n$ is the particle number density; $\Gamma_{\text{N}}$ the creation rate (note that $\dim[\Gamma_{\text{N}}] = \text{time}^{-1}$) and $\Theta$ represents the so called "expansion rate".

Note that from the divergence of the entropy current density

$$S^{\mu}_{;\mu} = (\sigma n)\Gamma_{\text{N}} + n\dot{\sigma} = s\Gamma_{\text{S}} > 0 \tag{12}$$

so

$$\dot{\sigma} = \sigma(\Gamma_{\text{S}} - \Gamma_{\text{N}}) \tag{13}$$

where $\sigma$ corresponds to the specific density of entropy and a superior "*dot*" means time derivative.

From the Eq. (12) we realize that in the absence of particle creation ($\Gamma_{\text{N}} \equiv 0$), only the product $n\dot{\sigma}$ (which must be greater than zero) remains linked to $S^{\mu}_{;\mu}$ *i.e.* a single term that establishes there must be creation of entropy exclusively in its specific form. It is known that the only dissipative mechanism associated exclusively with entropy production in its specific form is the cosmic bulk viscosity. Therefore the mechanism in question must be it.

We will adopt the term "*adiabatic*" for the regime in which $\dot{\sigma} = 0$ (*i.e.* $\Gamma_{\text{N}} = \Gamma_{\text{S}} \equiv \Gamma$).

## 3. Gravitational matter creation in the thermodynamics

With regard to thermodynamically "*open*" systems (*i.e.* those where creation occurs), it is valid to state that [7]:

$$\begin{aligned} dU &= \left[dQ + \frac{(\rho + P_{(0)})}{n}dN\right] - P_{(0)}dV = \\ &= dQ^{'} - P_{(0)}dV \ . \end{aligned} \tag{14}$$

where $U$ is the "internal energy"; $Q$ the "heat", $\rho$ the "energy density"; $P_{(0)}$ the isotropic (and in equilibrium) "pressure" and $V$ the comovel "volume".

Calculating the total differential of "entropy" $S$

$$\begin{aligned} TdS &= (dU + P_{(0)}dV) - \mu dN = \\ &= \left[dQ + (1 - 1)\frac{(\rho + P_{(0)})}{n}dN + \sigma T \, d(nV)\right] \geq 0 \end{aligned}$$

where $T$ is the temperature; and the definition for “chemical potential” was used

$$\mu \equiv (\rho + P_{(0)})/n - \sigma T \,. \tag{15}$$

In other hand

$$T dS = T\,(nV)\,d\sigma + \sigma T\,d(nV) \,. \tag{16}$$

Therefore in terms of this identity, assuming $dQ \equiv 0$ in the penultimate position (*i.e.* the heat $dQ'$ received by the system is entirely converted into the increase in the number of particles); creation, when considered exclusively, is a phenomenon of an “*adiabatic*” nature [9]

$$d\sigma = 0 = \dot{\sigma} \,. \tag{17}$$

In practical terms (outside of this model), even in a regime with only creation, there is specific entropy production due to the “uncompensated heat” expended for the thermalization of the created particles *a.e.*

Let us consider the EFE (3). From “*Bianchi Identity*” [3]

$$(G^{\mu}_{\nu})_{;\mu} = 0 \;\; \rightarrow \;\; d(\rho V) = -\bar{P} dV \,. \tag{18}$$

To relate the last one to (14) $(i)$ respecting $(dQ \equiv 0)$ and $(ii)$ under the condition $(\Delta T^{00} \equiv 0)$: the energy density is always the same (in any “comoving” frame of reference) we will assume that the cosmological pressure $\bar{P}$ can be decomposed in the form

$$\bar{P} \equiv P_{(0)} + P_c \,, \tag{19}$$

where $P_c$ corresponds to the Creation Pressure.

The only possible way for the perturbative terms $P_c$ to manifest themselves under our thermodynamic and geometric conditions is by doing

$$dU = -P_{(0)} dV - P_c\, dV \,. \tag{20}$$

Therefore

$$P_c = -\frac{(\rho + P_{(0)})}{n} \frac{d\,(nV)}{dV} \,. \tag{21}$$

This identity derives from the fact that the process is strictly “*adiabatic*” in nature.

Based on the definition of comoving volume

$$V = a^3(t) \;\; \rightarrow \;\; dV = 3a^2 \dot{a}\, dt \,, \tag{22}$$

so

$$P_c = -(\rho + P_{(0)}) \left[ \frac{1}{\Theta} \left( \frac{\dot{n}}{n} \right) + 1 \right] = -(\rho + P_{(0)}) \frac{\Gamma}{\Theta} \,, \tag{23}$$

final form to the Creation Pressure.

In this same regime, it is known (macroscopically) that the law of temperature evolution becomes [16]

$$\frac{\dot{T}}{T} = \left( \frac{\partial P_{(0)}}{\partial \rho} \right)_n \left( \Gamma - \Theta \right) \,. \tag{24}$$

The final forms for the laws of temperature evolution in the ultrarelativistic and low-temperature limits are, respectively,

$$\frac{\dot{T}}{T} = -\frac{\dot{a}}{a} + \frac{\Gamma}{3} \tag{25}$$

and

$$\frac{\dot{T}}{T} = -2 \left( \frac{\dot{a}}{a} - \frac{\Gamma}{3} \right) \,. \tag{26}$$

We will be interested in the results in the regime under both temperature limits to compare with the results obtained through the kinetic formulation.

## 4. Kinetic description of the matter creation

The first works on the path to the relativistic generalization of kinetic theory were proposed by Jüttner in 1911 and 1928 [17,18]. In the first work, Jüttner generalized Maxwell distribution function so that it was also valid in the context of special relativity. Subsequently, he obtained distribution functions for bosons and fermions. In 1935, A. Walker obtained a collision-free formulation for the theory of special relativity [19] (Boltzmann H-Theorem, 1936). The complete version of Boltzmann H-Theorem (*i.e.* with collisions) was only established in 1940. The generalization of this theorem to relativity was derived in [20,21] and finally in 1963 [22].

Relativistic kinetic theory is constituted by the parameter defined as the “Boltzmann distribution function”. This term, function $f(\vec{x}, \vec{p})$, parameterizes a volume element of a phase space and the number of components $N$ “within it”

$$N \equiv f(x, p)(P^0 dP^0)(\sqrt{g} d^3 x)(\sqrt{g} d^3 p) \,. \tag{27}$$

Note that this development already takes into account the curvature of spacetime.

### *4.1. The modified Boltzmann equation*

In this context, the BE under the influence of a gravitational field (geodesic equation in flat FLRW geometry) in terms of

$$p^2 \equiv -g_{ij} P^i P^j \;\Rightarrow\; p = \left( -g_{ij} P^i P^j \right)^{1/2} \tag{28}$$

and respecting the condition of being above the “*mass shell*”

$$p^2 \equiv E^2 - m^2 \;\Rightarrow\; \frac{\partial f}{\partial P^0} = 0 \tag{29}$$

where $m$ is the mass of the system, is described as

$$L(f) = \frac{df}{d\lambda} = E \left( \frac{\partial f}{\partial t} - H p \frac{\partial f}{\partial p} \right) \equiv \mathcal{C}(E) \,. \tag{30}$$

The term $\mathcal{C}(E)$ corresponds to some (kinetic) element to be modeled considering the phenomenological regime in action.

#### *4.1.1. The modified kinetic term* $\mathcal{C}(E)$

Now let us consider the “modified kinetic term” $\mathcal{C}(E)$ modeled to represent the gravitationally induced cosmological creation of matter [13].

The implementation of the regime with induced (gravitationally) particle production/creation will be done considering

$$\mathcal{C}(E) \equiv C(E) + I(E) \,, \tag{31}$$

where $C(E)$ represents the “standard (collisional) kinetic term” and $I(E)$ the “term responsible for describing the creation of matter due to the temporal evolution of the gravitational field of the expanding Universe”.

The modeling for the modified kinetic term $\mathcal{C}(E)$ adopted in this work takes into account the following aspects [13]:

- $C(E) \equiv 0$

  The physical consequences arising from the “standard collision term” are already well known in the literature (besides the fact that the particle creation process does not, by design, have a collisional nature).

- $I(E) \propto \Gamma^{\mu}_{\lambda\nu} P^{\lambda} P^{\nu}$

  The effects of the term $I(E)$ should disappear (in the Minkowski metric, all Christoffel symbols are identically zero) in the absence of gravity (*i.e.* when $d^2 x^{\mu} / d\lambda^2 = 0$);

- $I(E) \propto -\Gamma/\Theta$

  due to the macroscopic regime condition

  $$N^{\mu}_{;\mu} = \dot{n} + n\Theta \equiv n\Gamma \,. \tag{32}$$

  It should be emphasized that this condition on the *ansatz* establishes the “*adiabatic*" character $(\dot{\sigma} \equiv 0)$ for the regime in question.

Specifically, the physical motivation for the additional kinetic term $I(E)$ is linked to (as pointed out in [8] work) the (quantum-nature) production of matter related to variations in gravity, as suggested by the two previous items.

The simplest *ansatz* that satisfies the three previous conditions and taking into account that it must be $C(E)$, by construction, a scalar (which justifies the contraction of the indices), over the "*mass shell*" ($\partial f/\partial P^0 = 0$) is

$$C(E) = -A\left(\frac{\Gamma}{\Theta}\right)\Gamma^i_{\lambda\nu}P^\lambda P^\nu\frac{\partial f}{\partial P^i} = -A(P^0H)\left(\frac{\Gamma}{\Theta}\right)p\frac{\partial f}{\partial p}\,. \tag{33}$$

Integrating $L(f) = C(E)$ and conditioning the result to the regime $N^\mu_{;\mu} = n\Gamma$, we identify $A = 1$.

Therefore, the modified Boltzmann equation assumes its final form

$$\frac{\partial f}{\partial t} - Hp\frac{\partial f}{\partial p} = -H\left(\frac{\Gamma}{\Theta}\right)p\frac{\partial f}{\partial p}\,. \tag{34}$$

The two sections that follow are related because they are both a result of the implementation of the last equation.

### *4.2. Kinetic term of creation pressure*

Now let us obtain the term $P_c$ kinetically. If we multiply the BE (34) by $E(p)$ and then integrate it "term-by-term" over momentum space

$$\dot{\rho} - H\left(1 - \frac{\Gamma}{\Theta}\right)\left[-3(\rho + P_{(0)})\right] = 0\,, \tag{35}$$

which, when compared to the conservation relation of the EMT

$$T^{\mu\nu}_{;\mu} = \frac{1}{\sqrt{g}}\frac{\partial}{\partial x^\mu}\left(\sqrt{g}T^{\mu\nu}\right) + \Gamma^\nu_{\mu\lambda}T^{\mu\lambda} \equiv 0^\nu\,, \tag{36}$$

with

$$T^{\mu\nu} \equiv T^{\mu\nu}_{(0)} + \Delta T^{\mu\nu} = T^{\mu\nu}_{(0)} - g^{ii}P_c \tag{37}$$

implies

$$P_c = -(\rho + P_{(0)})\frac{\Gamma}{\Theta} \tag{38}$$

which is immediately identified with the relationship that characterizes $P_c$ obtained macroscopically.

### *4.3. The matter creation: kinetic law of temperature evolution*

Replacing the Boltzmann distribution function in thermodynamic equilibrium

$$f_{(0)} = e^{\alpha(t)-\beta(t)E(p)} \tag{39}$$

in (34), so

$$\dot{\alpha} - \dot{\beta}E + \beta\left(1 - \frac{\Gamma}{\Theta}\right)\frac{p^2}{E}H = 0\,. \tag{40}$$

Note that the results relevant to this and subsection B are immediately correlated to the implementation of the same modified BE (34).

#### *4.3.1. High temperatures*

In the "ultrarelativistic" regime ($p \simeq E$), identifying $\beta = 1/T$ (with $\dot{\alpha} \equiv 0$: solution of the last one),

$$\frac{\dot{T}}{T} = -\frac{\dot{a}}{a} + \frac{\Gamma}{3}\,, \tag{41}$$

according to the result obtained macroscopically.

- The planckian spectrum: CMB photon creation

  This issue was first discussed quite some time ago [23], but it was not completely resolved due to the lack of a properly modified BE that takes into account the creation of photons.

  The main objective now is to show, from fundamental principles, that under "*adiabatic*" creation conditions, the Planck spectrum is also preserved during the course of the expansion [24]. As expected, this occurs precisely due to the validity of the extended temperature law.

  The radiation field is described by the density, in phase space, of photons $f(x^\mu, p^\mu)$, or (equivalently) by the "occupation number" $n_\gamma(t, \nu)$.

$$n_\gamma(\nu, t) = \left(e^{\nu/T} - 1\right)^{-1}\,. \tag{42}$$

  The modified BE (in the "*adiabatic*" case with cosmic creation of photons) in the variable $\nu$ takes the form

$$\frac{\partial n_\gamma}{\partial t} - H\left(1 - \frac{\Gamma}{\Theta}\right)\nu\frac{\partial n_\gamma}{\partial \nu} = 0\,. \tag{43}$$

  Defining

$$B^2 \equiv \left(e^{\nu/T} - \epsilon\right)^{-2}\,, \tag{44}$$

  and doing the math

$$\frac{\partial n_\gamma}{\partial t} = B^2\frac{\nu}{T}\frac{\dot{T}}{T}e^{\nu/T} \tag{45}$$

$$\nu\frac{\partial n_\gamma}{\partial \nu} = -B^2\frac{\nu}{T}e^{\nu/T}\,, \tag{46}$$

  we conclude that

$$B^2\frac{\nu}{T}e^{\nu/T}\left(\frac{\dot{T}}{T} + \frac{\dot{a}}{a} - \frac{\Gamma}{3}\right) = 0\,. \tag{47}$$

  Therefore, the Planckian spectrum remains a solution to the modified Boltzmann equation (without distortion) when there is "*adiabatic*" photon creation (even if the temperature evolution law is modified).

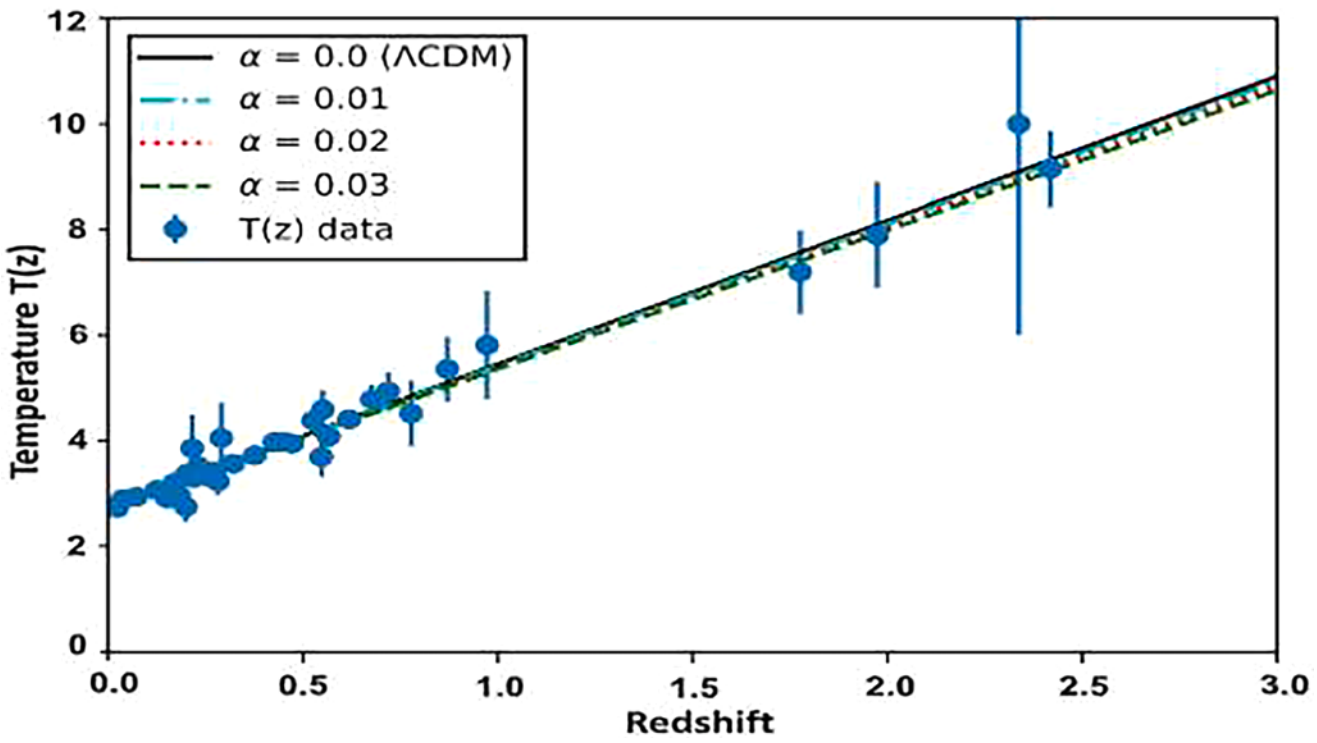

**Fig. 1.** The temperature $T(z)$ for constant photon creation rate [24]. The observational data indicated was collected from the reference.

\- Photon creation -

As a application, consider in this scenario photon's creation of the CMB at a rate $\Gamma = \Gamma_{(0)}$ constant from the time of recombination to the present [24]. In terms of the previous ones, we can then infer, in terms of $z$ (*redshift*),

$$T = T_0(1 + z)e^{-\alpha F(\Omega_m, z)}\,, \tag{48}$$

where $\alpha \equiv \Gamma/3H_0$ and

$$F(\Omega_m, z) = \int_{1/1+z}^{1}\left[\frac{\Omega_m}{x} + (1 - \Omega_m)x^2\right]^{-1/2}dx\,. \tag{49}$$

The Fig. 1 shows the function $T(z)$ for some selected values of the free parameter $\alpha$.

Here, we present a relationship between the theory discussed and observational data regarding the temperature evolution of the cosmic microwave background (based on the analysis of carbon monoxide absorption lines in primordial interstellar medium clouds) and the foreground

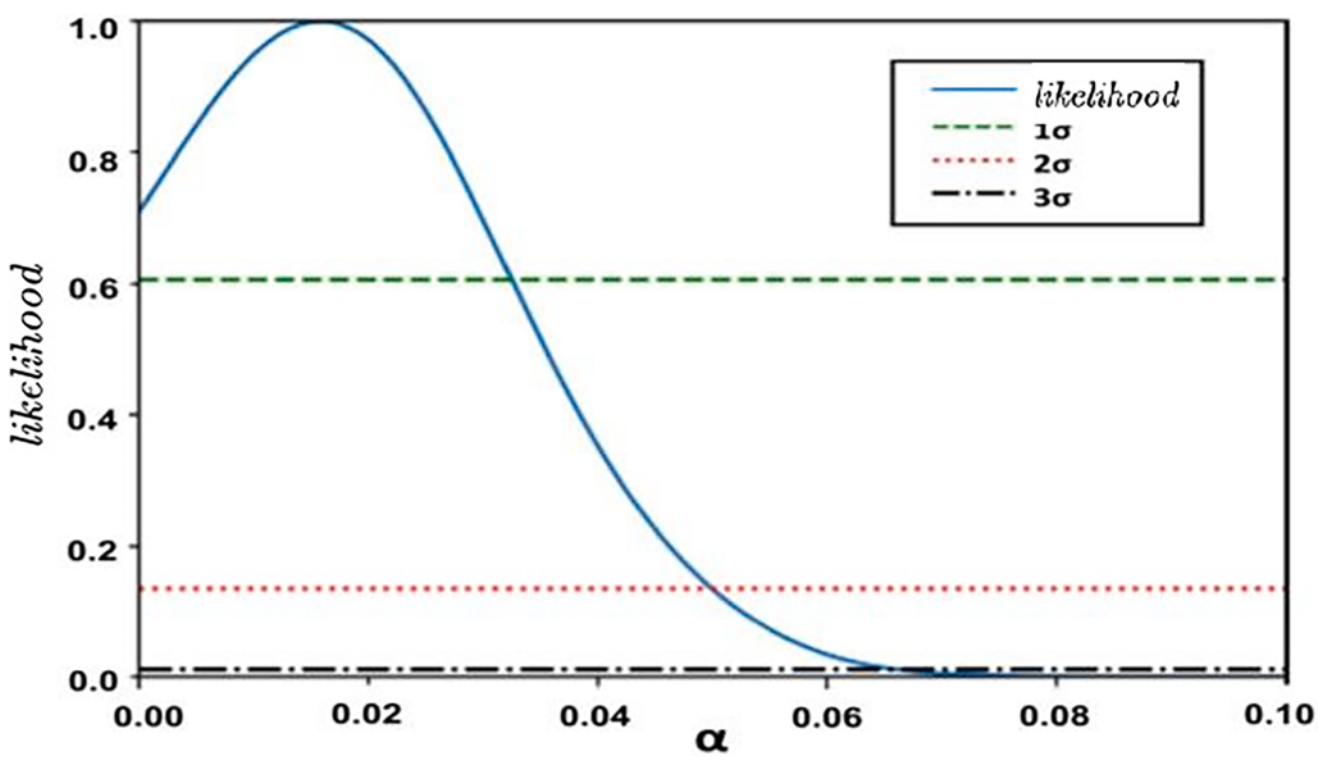

**Fig. 2.** The *likelihood* of the parameter $\alpha$ plotted in terms of the $\Gamma \equiv \Gamma_{(0)}$.

gravitational lens galaxy situated in front of the background quasar PKS 1830-211 [25,26].

For non-zero $\alpha$ and $z$, the temperature law is nonlinear and dependent on the Hubble constant $H_0$. Such a connection is absent in the law defined as the cosmic thermometer and can help relieve the current strain at $H_0$.

By the form taken by the BE in this regime we can ascertain that the "*adiabatic*" creation of photons preserves the Planckian character of the CMB radiation.

With the same data as the references [25,26] the *likelihood* (Fig. 2) of the parameter $\alpha$ was plotted in terms of the $\Gamma \equiv \Gamma_{(0)}$, and the value for $\alpha$ was $\alpha \simeq 0.0114^{+0.0174}_{-0.0176}$ with $1\sigma$ confidence level.

Note that the "*adiabatic*" photon creation process and the temperature law associated with him imply that the anisotropy pattern in the CMB will be slightly modified.

#### *4.3.2. Low temperatures*

In the "low temperature" regime

$$E \simeq m + \frac{p^2}{2m} \;, \tag{50}$$

what substituted in the relation (40) divided by $\dot{\beta}$ results in a differential equation whose solution is (40)

$$\alpha - \beta m = \text{constant} \tag{51}$$

allowing us to conclude that this is the final form of the law of temperature evolution in this regime

$$\frac{\dot{T}}{T} = -2\left(\frac{\dot{a}}{a} - \frac{\Gamma}{3}\right) \;, \tag{52}$$

also in agreement with the result obtained through the thermodynamic approach.

## 5. Formulation with first-order scalar perturbated $\mathcal{C}(E)$

The theory presented in sections II-IV is based (mainly) on the works [7–14], and served as a starting point for the development of the original result presented in this section: the formulation (of the model with creation) with modified kinetic term interpreted as a first-order scalar perturbation.

In this second approach, we will consider creation to be a first-order perturbative phenomenon

$$N^{\mu}_{;\mu} = n[f_{(0)}(1+\phi)]\,(\phi\Gamma) = n_{(0)}(\phi\Gamma) + O(\phi^2) \;. \tag{53}$$

In these terms,

$$N^{\mu}_{;\mu} = n_{(0)}(\phi\Gamma) = \dot{n} + n\Theta \;. \tag{54}$$

With the kinetic term corrected (considering the perturbation), the BE becomes

$$\frac{\partial f}{\partial t} - Hp\frac{\partial f}{\partial p} = f_{(0)}(\phi\Gamma)\,, \tag{55}$$

what integrated

$$\dot{n} + n\Theta \equiv \int (f_{(0)}\phi)d^3p \tag{56}$$

and identified with the (54) establishes

$$\int (f_{(0)}\phi)d^3p = n_{(0)}(\phi\Gamma) \;. \tag{57}$$

Regarding the conservation of the EMT

$$U_{\mu}(T^{\mu\nu})_{;\mu} = 0 = \dot{\rho} + (\rho + P)\Theta \tag{58}$$

which corresponds to the integral of the product of (54) by $E(p)$; is established

$$\int E(f_{(0)}\phi)d^3p = 0 \;. \tag{59}$$

Another important definition that will be used later is

$$\Delta T^{ij} = \frac{1}{3}g^{ij}\int (f_{(0)}\phi)\frac{p^2}{E}d^3p \equiv g^{ij}\bar{P}_{\phi} \;. \tag{60}$$

It is known that for high energies (no mass: $E = 1/\beta$)

$$E^2 = p^2 + m^2 + \frac{m^4}{4p^2} \tag{61}$$

and under the condition of being above the "*mass shell*"

$$E^2 = p^2 + m^2 \;\Rightarrow\; m^2 = E^2 - p^2 \tag{62}$$

is worthwhile the approximation

$$\int (f_{(0)}\phi)\frac{p^2}{E} \simeq -\frac{\beta m^2}{2}|\phi|n_{(0)} \;. \tag{63}$$

Having identified the relationships for $\Delta T^{ij}$ (macro and micro), we conclude that

$$\Gamma(\phi) = -\frac{1}{(\rho + P_{(0)})}\left(\frac{\dot{a}}{a}\right)\int (f_{(0)}\phi)\frac{p^2}{E}d^3p \tag{64}$$

From the sum of Einstein equations in thermodynamic equilibrium

$$8\pi G(\rho + P) = -2\dot{H} \quad (\dot{H} < 0) \;. \tag{65}$$

So

$$\Gamma(\phi) \simeq -2\pi G\,(\beta m^2)\left(\frac{H}{\dot{H}}\right)n_{(0)}|\phi| \;. \tag{66}$$

As for entropy,

$$s = -\int f_{(0)}(1+\phi)\ln[f_{(0)}(1+\phi)]d^3p + \int f_{(0)}(1+\phi)d^3p \;,$$

aproximating $\ln(1+\phi) \simeq \phi$,

$$s = \frac{1}{T}\int f_{(0)}(1+\phi)(E - \alpha T)d^3p + n_{(0)} + O(\phi^2)$$

$$s = \frac{\rho + P_{(0)} - \alpha T n}{T} + O(\phi^2) \;. \tag{67}$$

Entropy, therefore, is adiabatic in order $\phi$.

This consideration allows for the approximation [27]

$$L(f) \simeq L(f_{(0)}) = \left(\frac{\dot{A}}{A} - \dot{\beta}E + \beta\frac{p^2}{E}H\right)f_{(0)} \;. \tag{68}$$

Based on the conservation of the number of particles and the conservation of entropy in the equilibrium scenario $f_{(0)}$,

$$\frac{\dot{A}}{A} = \frac{\partial}{\partial t}\left(\beta\frac{\rho}{n_{(0)}}\right) \;, \tag{69}$$

so that, in the same scenario, the approximation

$$L(f_{(0)}) \simeq -\frac{\beta^2\,m^2}{6}Hf_{(0)} \tag{70}$$

is valid.

Describing $C(f)$ in the form

$$C(f) \simeq \frac{\beta}{3} \frac{p^2}{E} f_{(0)}(\phi\Gamma) \tag{71}$$

the BE ($E = 1/\beta$) identifies

$$|\phi| = \frac{\beta^2 m^2}{2} \left( \frac{H}{\not{\Gamma}} \right) , \tag{72}$$

what is considered in (66) establishes

$$\Gamma \simeq \beta^3 m^4 (\pi G) \left[ 1 - \frac{1}{H} \left( \frac{\ddot{a}}{\dot{a}} \right) \right]^{-1} n_{(0)} . \tag{73}$$

The original result presented here consists of the elaboration of a model under the consideration of the modified kinetic term being described in terms of the same first-order scalar perturbation in the equilibrium distribution function. This model is equivalent to the one proposed in the case with only bulk viscosity in [27]. Through such modeling we microscopically arrive at a form for the rate of matter creation $\Gamma$ as a function also of $\ddot{a}$: the accelerative term for the expansion of the *Cosmos*.

## 6. Concluding remarks

Assuming the validity of the Theory of General Relativity for describing the *Cosmos*, the acceleration of the Universe expansion in its final stages, witch is a well-established observational fact in the scientific community, can be explained by the existence of an exotic energy component that, in the literature, appears in various forms ans aspects.

The central objective of modern theoretical cosmology is to obtain a mathematical description consistent with astronomical observations, eliminating the hypothesis of consideration of this “dark term”. Once in possession of this hypothetical “definitive cosmological model”, we would be able to describe the evolution and formation of structures in the Universe.

This expansionist regime establishes a paradigm in cosmology both from a theoretical and observational point of view. It was observed that as results obtained by the macroscopic approach to describe this mechanism where recovered by the kinetic treatment proposed here in the regime with cosmic matter creation.

Therefore, the physical relevance of this work lies in proposing some phenomenology capable of justifying the dynamic character of the expansion of the *Cosmos* eliminating the condition of action/presence of some dark term for this purpose.

In this article we investigate the properties of the irreversible cosmological “*adiabatic*” cosmic matter creation in the flat FLRW geometry. The original result presented in this work consists of the (kinetic) determination of a form for the rate of matter creation, considering this rate to be a first-order perturbative factor in the equilibrium distribution function. This rate is dependent on time derivatives of the scaling factor $a(t)$, which relates the rate of creation to the universal expansion [1]. We also present a relationship between this model and observations in the case of photon creation.

It should be noted that the kinetic treatment of creation was discussed here only for the case of a flat geometry. The general unified case ($k = 0, \pm 1$), including a multi-component fluid [16], will be published in another article. In principle, adopting a reasonable *ansatz* for the creation rate $\Gamma$, the extension of the Boltzmann equation proposed here can be implemented by computational codes for physical cosmology (such as CMBFAST) in order to discuss the anisotropies of the CMB in the presence of gravitationally induced particle production.

## Declaration of competing interest

The authors declare that they have no known competing financial interests or personal relationships that could have appeared to influence the work reported in this paper.

## Acknowledgements

I am very grateful to an anonymous referees whose questions and comments contributed to improve the manuscript.

## Data availability

Data will be made available on request.

## Appendix A. The divergence of the flow of entropy

From the conservation of the disturbed EMT

$$-U_\mu \frac{\partial}{\partial x^\nu} (\Delta T^{\mu\nu}) = \frac{\partial \rho}{\partial x^\nu} U^\nu + (\rho + P) U^\nu_{;\nu} . \tag{A.1}$$

On the other hand

$$(nU^\mu)_{;\mu} = n\Gamma_{\mathrm{N}} \Rightarrow U^\mu_{;\mu} = \Gamma_{\mathrm{N}} - \frac{U^\mu}{n} n_{;\mu} . \tag{A.2}$$

So, considering the last and the Gibbs relation in (A.1)

$$-U_\mu \frac{\partial}{\partial x^\nu} (\Delta T^{\mu\nu}) = nT\dot{\sigma} + (\rho + P)\Gamma_{\mathrm{N}} . \tag{A.3}$$

Using

$$S^\mu_{;\mu} = (n\sigma U^\mu)_{;\mu} \Rightarrow \dot{\sigma} = \frac{1}{n} S^\mu_{;\mu} - \sigma\Gamma_{\mathrm{N}}$$

combined with Euler relation

$$\Rightarrow \dot{\sigma} = \frac{1}{n} S^\mu_{;\mu} - \frac{1}{T} \left[ \frac{(\rho + P)}{n} - \mu \right] \Gamma_{\mathrm{N}} . \tag{A.4}$$

Substituting this value for $\dot{\sigma}$ in the relation (A.3) we are left with only

$$S^\mu_{;\mu} = -\frac{U_\mu}{T} \frac{\partial}{\partial x^\nu} (\Delta T^{\mu\nu}) - \frac{n\mu}{T} \Gamma_{\mathrm{N}} . \tag{A.5}$$

From the relation

$$S^\mu_{;\mu} = n\dot{\sigma} + (\sigma n)\Gamma_{\mathrm{N}} = -\frac{P_c}{T} \Theta - \frac{n\mu}{T} \Gamma_{\mathrm{N}} > 0 \tag{A.6}$$

we arrive at

$$\left( \frac{\dot{\sigma}}{\sigma} \right) = -\frac{P_c}{T} \frac{\Theta}{(\sigma n)} - \frac{(\rho + P)}{T} \frac{\Gamma_{\mathrm{N}}}{(\sigma n)} . \tag{A.7}$$

Note that in the scenario with only binary collisions (no creation) the relation (A.7) identifies $P_c = \Pi$: the viscous pressure.